\documentclass[
    aps,
    prl,
    reprint,
    preprintnumbers,
    amsmath,
    amssymb
]{revtex4-2}

\usepackage{graphicx}
\usepackage{bm}

\begin{document}

\preprint{\makebox[\textwidth][l]{\textbf{OUJ-FTC-28}}}

\title{General Formulation of Sphaleron Solutions in the $SU(2)_L$ Gauge-Higgs Theory}

\author{Yoshiki Matsuoka}

\email[Email: ]{machia1805@gmail.com}

\affiliation{
Nature and Environment, Faculty of Liberal Arts,
The Open University of Japan, Chiba 261-8586, Japan
}

\begin{abstract}
We give a general formulation of sphaleron solutions in
the Standard Model with $g_Y=0$. In particular, we examine
whether the Klinkhamer--Manton sphaleron and the axially
symmetric multisphalerons can be obtained without assuming
spherical and axial symmetries, respectively.
For this purpose, we apply the Hodge decomposition on $S^2$
to the angular components of the $SU(2)_L$ gauge field.
By expanding the two scalar functions thus obtained and
the Higgs doublet in terms of spherical harmonics, we derive
a set of coupled radial equations. We reproduce the
Klinkhamer--Manton solution and obtain results consistent
with the known multisphalerons for the azimuthal winding
numbers $n=2$, $3$, and $4$. The present formulation allows us to describe the known solutions in a unified manner and to search for new solutions within the same framework.
\end{abstract}

\maketitle
\righthyphenmin=3
\setlength{\abovedisplayskip}{6pt plus 2pt minus 3pt}
\setlength{\belowdisplayskip}{6pt plus 2pt minus 3pt}
\setlength{\abovedisplayshortskip}{2pt plus 1pt}
\setlength{\belowdisplayshortskip}{5pt plus 1pt minus 2pt}
\setlength{\intextsep}{7pt plus 1pt minus 2pt}
\setlength{\dbltextfloatsep}{10pt plus 2pt minus 2pt}
\setlength{\textfloatsep}{9pt plus 2pt minus 2pt}

\textit{Introduction.---}Manton pointed out that the topology
of the Weinberg--Salam theory suggests the existence of
an unstable static solution of finite energy~\cite{Manton1983}.
Subsequently, Klinkhamer and Manton obtained such a
solution, which they called the sphaleron~\cite{KlinkhamerManton1984}.
For a vanishing weak mixing angle, the energy density of
the Klinkhamer--Manton (KM) sphaleron is spherically
symmetric. Even in this case, there exist axially symmetric
multisphalerons~\cite{KleihausKunz1994a,BrihayeKunz1994,KleihausKunz1994b}
and sphalerons having only discrete spatial
symmetries~\cite{KleihausKunzMyklevoll2004}.

In this work, we retain the full angular dependence of the
fields and examine what kinds of solutions are obtained
without imposing any spatial symmetry in the interior of
the computational domain.

\textit{Static field equations.---}We set the $U(1)_Y$ gauge coupling
constant $g_Y$ equal to zero and consider the $SU(2)_L$
gauge field $W_\mu^a$ and the Higgs doublet $\Phi$.
Taking $W_0^a=0$, we introduce the dimensionless quantities
\begin{equation}
\label{eq:units}
\begin{gathered}
\mathbf y=gv\mathbf x,\quad \xi=|\mathbf y|,\quad
\varphi=\sqrt2\,\Phi/v,\\
\eta=\frac{m_H}{m_W},\qquad
\kappa=\frac{\lambda}{g^2}=\frac{\eta^2}{8}.
\end{gathered}
\end{equation}
Here, $g$ and $v$ denote the $SU(2)_L$ gauge coupling
constant and the vacuum expectation value of the Higgs
field, respectively. We have $m_W=gv/2$ and
$m_H=\sqrt{2\lambda}v$.
Putting $A_i\,dy^i=gW_i^a t^a dx^i$, where $t^a=\sigma^a/2$,
we can write the static energy $E$ in units of $4\pi v/g$ as
\begin{equation}
\label{eq:energy}
\begin{aligned}
\mathcal B&=\frac{gE}{4\pi v}
=\frac1{4\pi}\int d^3y\,\biggl[
\frac14 F_{ij}^a F_{ij}^a\\
&\quad+\frac12|D_i\varphi|^2
+\frac{\kappa}{4}(|\varphi|^2-1)^2\biggr].
\end{aligned}
\end{equation}
We have used $D_i=\partial_{y^i}-iA_i$ and $F_{ij}=i[D_i,D_j]$.
By varying Eq.~\eqref{eq:energy} with respect to $A_i$
and $\varphi^\dagger$, we obtain the equations of motion
\begin{equation}
\label{eq:static}
\begin{aligned}
\mathcal D_j F_{ji}&=j_i,\\
j_i^a&=-\operatorname{Im}(\varphi^\dagger t^a D_i\varphi),\\
D_i D_i\varphi&=\kappa(|\varphi|^2-1)\varphi.
\end{aligned}
\end{equation}
Here, $j_i=j_i^a t^a$ and $\mathcal D_i X=\nabla_i X-i[A_i,X]$.
Taking the radial gauge $A_\xi=0$, we can rewrite
Eq.~\eqref{eq:static} as
\begin{equation}
\label{eq:radial}
\begin{aligned}
A_A''+\xi^{-2}\mathcal D^B F_{BA}&=j_A,\\
(\xi^2\varphi')'&=-D^A D_A\varphi\\
&\quad+\kappa\xi^2(|\varphi|^2-1)\varphi,\\
\mathcal D^A A_A'+\xi^2 j_\xi&=0.
\end{aligned}
\end{equation}
A prime denotes differentiation with respect to $\xi$.
The angular indices are raised with the metric on $S^2$.
Note that the last equation in Eq.~\eqref{eq:radial} is
obtained by varying $A_\xi$. If we put $A_\xi=0$ in
Eq.~\eqref{eq:energy} before taking the variation, we lose
this equation. We therefore impose it as a constraint.

At the origin, we require $A_A=O(\xi^2)$ and
$\varphi=\varphi_0+O(\xi)$. For the energy to be finite,
we require $F_{ij},D_i\varphi\to0$ and $|\varphi|\to1$
as $\xi\to\infty$.

\textit{Hodge decomposition and spherical harmonic ex\-pan\-sion.---}Let
us consider $A_A^a$ for a fixed value of $\xi>0$.
For each $a$, $A_A^a$ is a one-form on $S^2$. Since
$H^1_{\rm dR}(S^2)=0$, its harmonic part vanishes.
By making use of the Hodge decomposition, we can therefore
express $A_A^a$ in terms of two scalar functions as
\[
A_A^a=\nabla_A\alpha^a+\epsilon_A{}^B\nabla_B\beta^a,
\qquad \epsilon_{\theta\phi}=\sin\theta .
\]
Since only the angular derivatives of $\alpha^a$ and
$\beta^a$ appear in $A_A^a$, we take their averages over
$S^2$ to be zero.

We expand $\alpha^a$, $\beta^a$ and each component of
$\varphi$ in terms of the real orthonormal spherical
harmonics $Y_p$, where $p=(\ell,m)$, $L_p=\ell(\ell+1)$
and $-\Delta_{S^2}Y_p=L_pY_p$.

To separate out the angular Laplacian in the Higgs field
equation, we put $D_A=\nabla_A-iA_A$ with $A_A=A_A^a t^a$
in Eq.~\eqref{eq:radial} and define
\[
\begin{aligned}
\mathcal N_\varphi
&=i(\nabla^A A_A)\varphi+2iA^A\nabla_A\varphi\\
&\quad+A^A A_A\varphi+\kappa\xi^2(|\varphi|^2-1)\varphi .
\end{aligned}
\]
The first three terms arise from the gauge interaction
and the last one from the Higgs potential.
Projecting the Higgs field equation onto $Y_p$, we obtain
\begin{equation}
\label{eq:projection}
\begin{gathered}
(\xi^2\varphi')'+\Delta_{S^2}\varphi=\mathcal N_\varphi\\
\Longrightarrow\quad
(\xi^2 h_p')'-L_p h_p
=\int_{S^2}Y_p\mathcal N_\varphi\,d\Omega.
\end{gathered}
\end{equation}
Here, $h_p$ is the coefficient of $Y_p$ in the expansion
of $\varphi$. For $\ell\ge1$, we introduce the vector
spherical harmonics
\begin{equation}
\label{eq:harmonics}
E_{pA}=\frac{\nabla_A Y_p}{\sqrt{L_p}},\qquad M_{pA}=\epsilon_A{}^B E_{pB}.
\end{equation}
Denoting $E_{pA}$ and $M_{pA}$ collectively by $V_{IA}$,
with $I=(E,p)$ or $(M,p)$, we have
\begin{equation}
\label{eq:expansion}
\begin{aligned}
\mathbf A_A(\xi,\Omega)&=\sum_I\mathbf z_I(\xi)V_{IA}(\Omega),\\
\mathbf z_I&=\int V_I^A\mathbf A_A\,d\Omega,\\
\varphi(\xi,\Omega)&=\sum_p h_p(\xi)Y_p(\Omega),\\
h_p&=\int Y_p\varphi\,d\Omega.
\end{aligned}
\end{equation}
Boldface denotes vectors in the internal space of $SU(2)_L$.
Denoting the coefficients of $Y_p$ in $\alpha^a$ and
$\beta^a$ by $\alpha_p^a$ and $\beta_p^a$, we have
$z_{(E,p)}^a=\sqrt{L_p}\,\alpha_p^a$ and
$z_{(M,p)}^a=\sqrt{L_p}\,\beta_p^a$.
Since $\nabla_A Y_{00}=0$, the sum over $\ell$ starts
from 1 for $\mathbf A_A$ and from 0 for $\varphi$.
For each $\ell$, we retain all $m$.

\textit{Projection of the nonlinear terms.---}Using
Eq.~\eqref{eq:expansion}, we project $|\varphi|^2$ and
$\epsilon^{AB}[A_A,A_B]$ onto $Y_p$ and $A_A\varphi$
onto $V_{IA}$. The angular integrals are given by
\begin{equation}
\label{eq:overlaps}
\begin{aligned}
G_{pqr}&=\int Y_p Y_q Y_r\,d\Omega,\\
D_{pIJ}&=\int Y_p V_I^A V_{JA}\,d\Omega,\\
W_{pIJ}&=\int Y_p\epsilon^{AB}V_{IA}V_{JB}\,d\Omega.
\end{aligned}
\end{equation}
For example, $Y_qY_r=\sum_p G_{pqr}Y_p$.
Here, $G_{pqr}$ is totally symmetric, $D_{pIJ}=D_{pJI}$
and $W_{pIJ}=-W_{pJI}$.

Putting $Z_I=z_I^a t^a$,
$e_{Ip}=\sqrt{L_p}\,\delta_{I,(E,p)}$ and
$b_{Ip}=\sqrt{L_p}\,\delta_{I,(M,p)}$, we obtain the
expansion coefficients of $\epsilon^{AB}\mathbf F_{AB}/2$,
$D_A\varphi$ and $|\varphi|^2-1$, respectively, as
\begin{equation}
\label{eq:products}
\begin{aligned}
\mathbf B_p&=b_{Ip}\mathbf z_I+\tfrac12W_{pIJ}\mathbf z_I\times\mathbf z_J,\\
U_I&=e_{Ip}h_p-iD_{pIJ}Z_Jh_p,\\
S_p&=G_{pqr}\operatorname{Re}(h_q^\dagger h_r)-\sqrt{4\pi}\,\delta_{p,00}.
\end{aligned}
\end{equation}
Here, $e_{I,00}=b_{I,00}=0$, and the summation over
repeated mode indices is understood.
Substituting Eq.~\eqref{eq:expansion} into
Eq.~\eqref{eq:energy} and making use of the orthonormality
of $Y_p$ and $V_{IA}$, we obtain
\begin{equation}
\label{eq:reduced-energy}
\begin{aligned}
4\pi\mathcal B&=\int_0^\infty d\xi\,\biggl[
\frac{|\mathbf z_I'|^2}{2}
+\frac{\xi^2|h_p'|^2}{2}\\
&\quad+\frac{|\mathbf B_p|^2}{2\xi^2}
+\frac{|U_I|^2}{2}
+\frac{\kappa\xi^2 S_p^2}{4}\biggr].
\end{aligned}
\end{equation}

\IfFileExists{Fig1.eps}{
\begin{figure*}[t]
\centering
\includegraphics[width=0.73\textwidth]{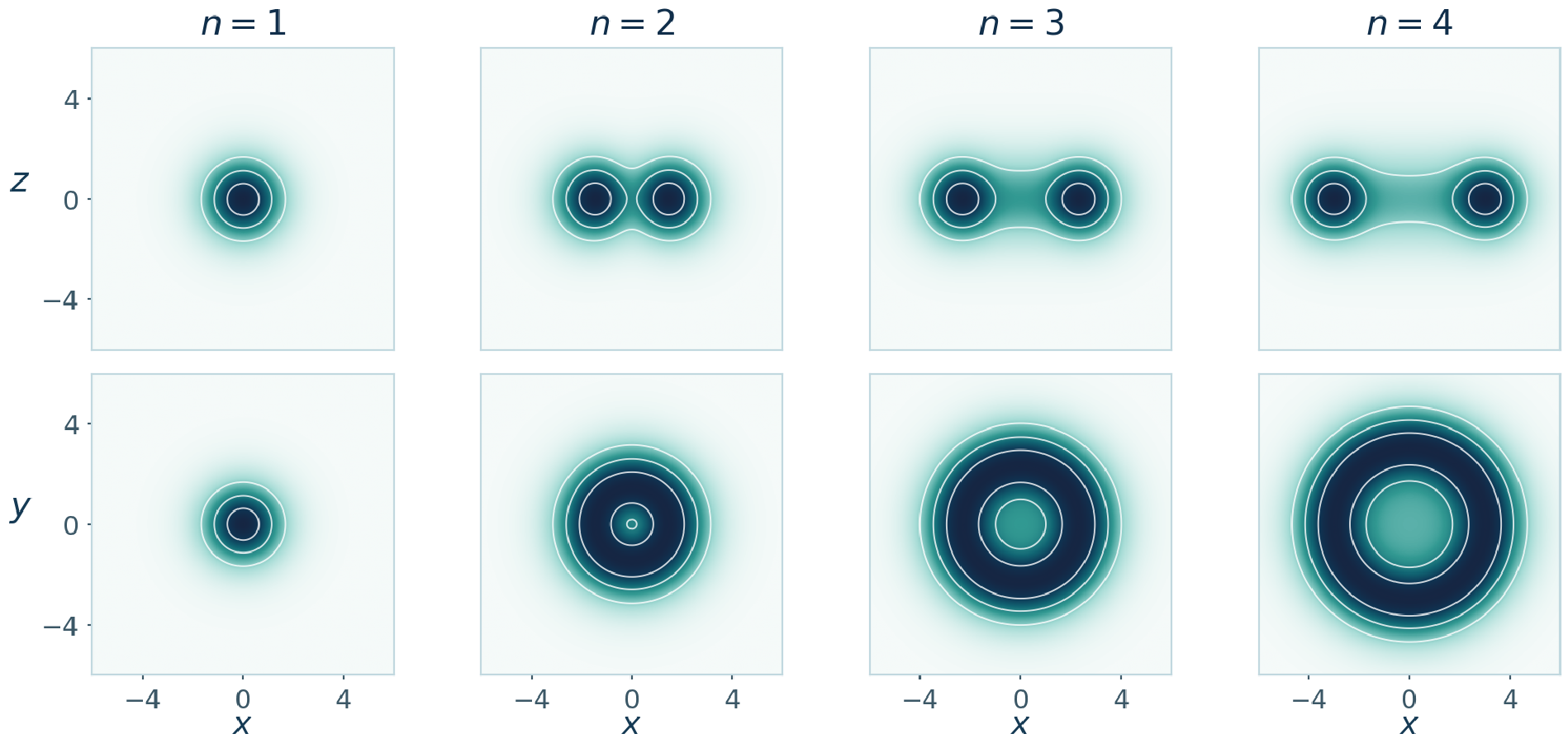}
\caption{Energy density distributions of the sphalerons for
winding numbers $n=1$, 2, 3, and 4 (from left to right).
The upper and lower panels show sections through the symmetry
axis ($y=0$) and perpendicular to it ($z=0$), respectively.
The energy density increases from white through teal to dark
blue. White curves denote contours of constant energy density.
For $n=1$, the distribution is spherically symmetric with a
maximum at the origin. For $n\ge2$, it is toroidal.
The two maxima in the $y=0$ plane correspond to a single ring
in the $z=0$ plane. The radius of the ring increases with $n$.}
\label{fig:sections}
\end{figure*}
}{}

Varying Eq.~\eqref{eq:reduced-energy} with respect to
$\mathbf z_I$ and $h_p^\dagger$ and taking into account
the last equation in Eq.~\eqref{eq:radial}, we obtain
\begin{equation}
\label{eq:modes}
\begin{aligned}
\mathbf z_I''&=
\frac{b_{Ip}\mathbf B_p+W_{pIJ}\mathbf z_J\times\mathbf B_p}{\xi^2}\\
&\quad-D_{pIJ}\operatorname{Im}(h_p^\dagger\mathbf t U_J),\\
(\xi^2 h_p')'&=e_{Ip}U_I+iD_{pIJ}Z_J U_I\\
&\quad+\kappa\xi^2 G_{pqr}S_q h_r,\\
\mathbf0&=-e_{Ip}\mathbf z_I'+D_{pIJ}\mathbf z_I\times\mathbf z_J'\\
&\quad-\xi^2G_{pqr}\operatorname{Im}(h_q^\dagger\mathbf t h_r').
\end{aligned}
\end{equation}
The third equation is the projection of the constraint
onto $Y_p$. Before truncation, Eq.~\eqref{eq:modes}
retains the full angular dependence of the fields.

\textit{Klinkhamer--Manton solution.---}Let us examine
which modes in Eq.~\eqref{eq:expansion} contribute to
the KM solution. Putting $\mathbf n=\mathbf y/\xi$,
$\mathbf e_A=\mathbf n\times\partial_A\mathbf n$,
$U=i\mathbf n\cdot\boldsymbol\sigma$ and $\chi=(0,1)^T$,
we can write the KM solution~\cite{KlinkhamerManton1984} as
\begin{equation}
\label{eq:km-fields}
\mathbf A_A=-2f(\xi)\mathbf e_A,\qquad \varphi=h(\xi)U\chi .
\end{equation}
Since $\mathbf e_A=\epsilon_A{}^B\partial_B\mathbf n$,
we have $\alpha^a=0$ and $\beta^a=-2f(\xi)n^a$.
Each $n^a$ is a linear combination of $Y_{1m}$. Thus,
only the $M$ modes with $\ell=1$ appear in $\mathbf A_A$.
Since $U$ is linear in $\mathbf n$, the Higgs doublet
also contains only the $\ell=1$ modes in this gauge.

In this case, we have $|\varphi|^2=h^2$,
$D_A\varphi=h(1-f)(\partial_A U)\chi$ and
$\mathbf F_{AB}=-4f(1-f)\epsilon_{AB}\mathbf n$.
Substituting these expressions into Eq.~\eqref{eq:energy},
we find that the angular dependence cancels in the energy
density and obtain
\begin{equation}
\label{eq:km-energy}
\begin{aligned}
\mathcal B_{\rm KM}&=\int_0^\infty d\xi\,\biggl[
4f'^2+\frac{8f^2(1-f)^2}{\xi^2}
+\frac{\xi^2 h'^2}{2}\\
&\quad+h^2(1-f)^2
+\frac{\kappa\xi^2}{4}(h^2-1)^2\biggr].
\end{aligned}
\end{equation}
By varying Eq.~\eqref{eq:km-energy} with respect to
$f$ and $h$, we obtain
\begin{equation}
\label{eq:km-radial}
\begin{aligned}
\xi^2 f''&=2f(1-f)(1-2f)-\tfrac14\xi^2h^2(1-f),\\
(\xi^2h')'&=2h(1-f)^2+\kappa\xi^2(h^2-1)h .
\end{aligned}
\end{equation}
The boundary conditions are $f(0)=h(0)=0$ and
$f(\infty)=h(\infty)=1$.

\textit{Numerical analysis.---}Taking $\eta=125.1/80.4
\simeq1.556$ and $\kappa\simeq0.30263$, we obtain
$\mathcal B_{\rm KM}=1.916038$ by solving
Eq.~\eqref{eq:km-radial}.

We next investigate whether the KM energy and the spherical symmetry of the energy density can be recovered from the general mode expansion (7) without imposing the ansatz (12) on the interior fields.

For this purpose, we supplement Eq. (7) with the spherical harmonic expansion of the radial component $A_\xi^a$. We employ a background gauge in place of the radial gauge used in deriving Eq. (11), allowing us to retain all nine spatial gauge field components and the four real components of the Higgs doublet.

We retain all $m$ for each $\ell\le L$, including both $E$ and $M$ modes for $\ell\ge1$. The outer boundary values are fixed, while no spherical, axial, or reflection symmetry is imposed on the interior fields.

Denoting the discretized fields by $q$, we expand the
residual $\mathcal R(q)$ at the $k$th Newton step as
\begin{equation}
\label{eq:linearization}
\begin{aligned}
\mathcal R(q_k+\delta q_k)&\simeq\mathcal R(q_k)+J_k\delta q_k,\\
J_k&=\left.\frac{\partial\mathcal R}{\partial q}\right|_{q_k}.
\end{aligned}
\end{equation}
We solve the linear equation for $\delta q_k$ approximately
by the MINRES method and obtain $q_{k+1}$ from
\begin{equation}
\label{eq:newton}
J_k\delta q_k=-\mathcal R(q_k),\qquad q_{k+1}=q_k+\delta q_k .
\end{equation}

\begin{table}[!htb]
\caption{Convergence to the KM solution. $\Delta$ denotes
the relative deviation of the initial energy from
$\mathcal B_{\rm KM}$ and $N$ the number of Newton steps.}
\label{tab:km}
\centering
\begin{tabular}{ccccc}
\hline\hline
$\Delta$ & Initial & First step & Final & $N$ \\
\hline
$-1\%$ & 1.896878 & 1.916142 & 1.916038 & 4 \\
$+1\%$ & 1.935198 & 1.916039 & 1.916038 & 3 \\
\hline\hline
\end{tabular}
\end{table}

We consider two cases, one with an initial energy $1\%$
below $\mathcal B_{\rm KM}$ and the other $1\%$ above it.
In both cases, we obtain
$\mathcal B_{\rm KM}=1.916038$ (Table~\ref{tab:km}). Note that even in the
former case the energy exceeds $\mathcal B_{\rm KM}$
after the first Newton step.

\begin{table}[!htb]
\caption{Initial and final energies for each winding number
$n$. $L$ is the largest $\ell$ on the finer grid.}
\label{tab:winding}
\centering
\setlength{\tabcolsep}{4pt}
\begin{tabular}{ccccc}
\hline\hline
$n$ & $\mathcal B_{\rm ini}$ & $\mathcal B_{\rm fin}$
& $\mathcal B_{\rm fin}/\mathcal B_{\rm KM}$ & $L$ \\
\hline
1 & 1.979213 & 1.916038 & 1.000 &  7 \\
2 & 4.276628 & 3.863095 & 2.016 & 13 \\
3 & 7.423746 & 5.898795 & 3.079 & 18 \\
4 & 11.462110 & 8.023235 & 4.187 & 22 \\
\hline\hline
\end{tabular}
\end{table}

Table~\ref{tab:winding} shows the energies for $n=1$--4.
For $n=2$, 3, and 4, they are 2.016, 3.079, and 4.187 times
the KM energy, respectively.
\IfFileExists{Fig1.eps}{The corresponding energy density
distributions are shown in Fig.~\ref{fig:sections}.}{}

\textit{Bifurcation to a nonaxially symmetric solution for $n=2$.---}\textit{Bifurcation to a nonaxially symmetric solution
for $n=2$.---}Let us now vary the Higgs boson mass
and examine the stability of the axially symmetric
multisphaleron for $n=2$ against perturbations which
break axial symmetry.
In the radial gauge, we make use of the expansion
in Eq.~\eqref{eq:expansion} and evaluate the second
variation of the energy given in
Eq.~\eqref{eq:reduced-energy}.

To factor out the azimuthal dependence of the
background fields, we introduce a basis which
rotates about the third axis in isospin space
by an angle $n\phi$, where $\phi$ denotes the
azimuthal angle.
Denoting the azimuthal wave number of the
perturbations in this basis by $k$, we consider
the $k=2$ modes which break axial symmetry but
preserve reflection symmetry with respect to
the equatorial plane.
We find that the curvature of the energy along
the lowest of these modes is positive for
$\eta=1.301$ and negative for $\eta=1.303$.
Thus, the curvature changes sign at
$m_H/m_W\simeq1.302$.

Taking this mode as an initial perturbation,
we numerically solve the coupled radial equations
in Eq.~\eqref{eq:modes} by fixing its amplitude
and treating $\eta$ as an additional unknown.
We thus obtain a branch of static solutions
without axial symmetry extending from the
bifurcation point toward smaller values of $\eta$.
Interestingly, the zero of the Higgs field at
the origin for the axially symmetric solution
splits into two in the equatorial plane.
Along the branch we have traced in the vicinity
of the bifurcation point, the distance between
the two zeros increases as $\eta$ decreases.

\textit{Conclusion.---}Using the Hodge decomposition on
$S^2$, we have derived coupled radial equations for sphalerons
in the Standard Model with $g_Y=0$. Without imposing any
spatial symmetry in the interior of the computational domain,
we have reproduced the KM solution for $n=1$.
For $n=2$, 3, and 4, the energies and toroidal energy density
distributions are consistent with those of the axially
symmetric multisphalerons obtained by Kleihaus and
Kunz~\cite{KleihausKunz1994a,KleihausKunz1994b}.
For $n=2$, our results further suggest that a branch of
sphaleron solutions without axial symmetry emerges at
$m_H/m_W\simeq1.302$.

\begin{samepage}
\begin{acknowledgments}
\textit{Acknowledgments.---}I would like to express my sincere
gratitude to Akio Sugamoto (Ochanomizu University),
Shiro Komata and Ken Yokoyama (The Open University of Japan),
So Katagiri (Ibaraki University),
Naoyuki Haba, Yasuhiro Shimizu, and Taiga Yoshimura
(Osaka Metropolitan University), and
Toshifumi Yamada (Meiji Gakuin University)
for their many helpful comments.
I am particularly indebted to Akio Sugamoto and Naoyuki Haba
for their frank criticism, which is always to the point.
I would also like to thank Ken Yokoyama once again for his
comments on the mathematical aspects of this work.
\end{acknowledgments}
\end{samepage}

\end{document}